\documentclass[letterpaper, 10 pt, conference]{ieeeconf}  

\IEEEoverridecommandlockouts                              

\usepackage{amsmath,amssymb}
\usepackage{array}
\usepackage{cite}
\usepackage{amsfonts}
\usepackage{graphicx} 
\usepackage{epsfig} 
\usepackage{epstopdf}
\usepackage{epic}
\usepackage[percent]{overpic}
\usepackage{float}
\usepackage{algpseudocode}
\usepackage{algorithm}
\usepackage{footnote}
\usepackage{balance}
\usepackage{mathrsfs}
\usepackage{mathtools}
\usepackage{times} 
\usepackage{makeidx}
\usepackage{float}
\usepackage{url}
\usepackage[hidelinks]{hyperref}
\usepackage{flexisym}
\usepackage{chngcntr}
\usepackage{array}
\usepackage{subfigure}
\usepackage{color}
\usepackage[pdftex,dvipsnames]{xcolor}
\usepackage{lipsum} 
\usepackage{ulem}
\usepackage{xargs}
\usepackage{setspace}
\usepackage{cleveref}
\usepackage{multirow}
\usepackage{eurosym,rotating,booktabs}
\usepackage[flushleft]{threeparttable}
\usepackage{setspace}
\usepackage{textcomp}
\usepackage{footnote}
\usepackage{tikz}
\usepackage{xcolor,colortbl}
\usepackage{siunitx}
\usepackage{nccmath}

\newcommand*{\QEDA}{\null\nobreak\hfill\ensuremath{\blacksquare}}%

\newcommand{\simiid}[1]{\mathbin{\overset{#1}{{\tiny \textrm{\kern\z}} \sim}}}%

\algnewcommand\algorithmicforeach{\textbf{for each}}
\algdef{S}[FOR]{ForEach}[1]{\algorithmicforeach\ #1\ \algorithmicdo}
\algdef{SE}[FOR]{NoDoFor}{EndFor}[1]{\algorithmicfor\ #1}{\algorithmicend\ \algorithmicfor}
\algdef{SE}[IF]{NoThenIf}{EndIf}[1]{\algorithmicif\ #1}{\algorithmicend\ \algorithmicif}%
\algdef{SE}[WHILE]{NoDoWhile}{EndWhile}[1]{\algorithmicwhile\ #1}{\algorithmicend\ \algorithmicwhile}%

\newtheorem{assumption}{Assumption}
\newtheorem{proposition}{Proposition}
\newtheorem{problem}{Problem}

\DeclareSymbolFont{symbolsC}{U}{txsyc}{m}{n}
\DeclareMathSymbol{\notniFromTxfonts}{\mathrel}{symbolsC}{61}

\usepackage{ulem}
\usepackage{xargs}
\usepackage{cleveref}
\let\llncssubparagraph\subparagraph
\let\subparagraph\paragraph
\usepackage[compact]{titlesec}
\let\subparagraph\llncssubparagraph

\titlespacing*{\section}{0pt}{*1}{*1}
\titlespacing*{\subsection}{0pt}{*.5}{*.5}

\def\BibTeX{{\rm B\kern-.05em{\sc i\kern-.025em b}\kern-.08em
    T \kern-.1667em\lower.7ex\hbox{E}\kern-.125emX}}

\usepackage{booktabs}
\usepackage{multirow}
\usepackage{array}
\usepackage[T1]{fontenc}
\usepackage[utf8]{inputenc} 
\usepackage{tabularx,ragged2e,booktabs}
\newcolumntype{C}[1]{>{\Centering}m{#1}}

\usepackage{makecell}
\usepackage{amsmath}
\usepackage{amsfonts}

\title{
Multi-Agent Cautious Model Predictive Control via\\ Distributed Gaussian Processes
}

\author{
Meet Gandhi 
and George P. Kontoudis
\thanks{M. Gandhi and G. P. Kontoudis are with the Mechanical Engineering Department, Colorado School of Mines, Golden, CO, USA. \{meet\_gandhi, george.kontoudis\}@mines.edu}
}%

\begin{document}

\maketitle
\thispagestyle{empty}
\pagestyle{empty}

\begin{abstract}

Multi-agent control under uncertainty is challenging due to model mismatch, disturbances, and inter-agent interactions. We propose a Distributed Gaussian Process-based Model Predictive Control (DGP-MPC) method that enables collaborative learning of residual dynamics while preserving real-time control. The method introduces a two-layer asynchronous coupled architecture that 
separates distributed GP learning from high-frequency control. Agents achieve consensus on GP hyperparameters using the alternating direction method of multipliers and aggregate local predictions using the robust Bayesian committee machine to obtain a global GP model. 
The resulting predictive mean and uncertainty are incorporated into a cautious MPC formulation. We further prove that the aggregated predictive uncertainty is reduced relative to local models under mild information conditions. 
Numerical experiments with up to twelve quadrotors demonstrate improved tracking performance, faster adaptation, a larger 
inter-agent separation margin, and real-time multi-agent control. 

\end{abstract}

\section{Introduction}
Multi-agent systems, including connected vehicles, robot swarms, and satellite constellations, are increasingly deployed for distributed sensing and cooperative control tasks~\cite{Amirkhani2021Consensus,sun2024integrated}. 
These systems operate in dynamic and uncertain environments where 
unmodeled nonlinearities, inter-agent interactions, and 
disturbances can 
degrade performance and compromise safety-critical objectives such as collision avoidance and trajectory tracking~\cite{wen2023distributed,mestres2024distributed}. Conventional distributed control approaches typically assume known or bounded dynamics, leading to conservative policies that limit performance and scalability in large-scale systems~\cite{qin2016recent}. 

\begin{figure}[!t]
	\includegraphics[width=.9\columnwidth]{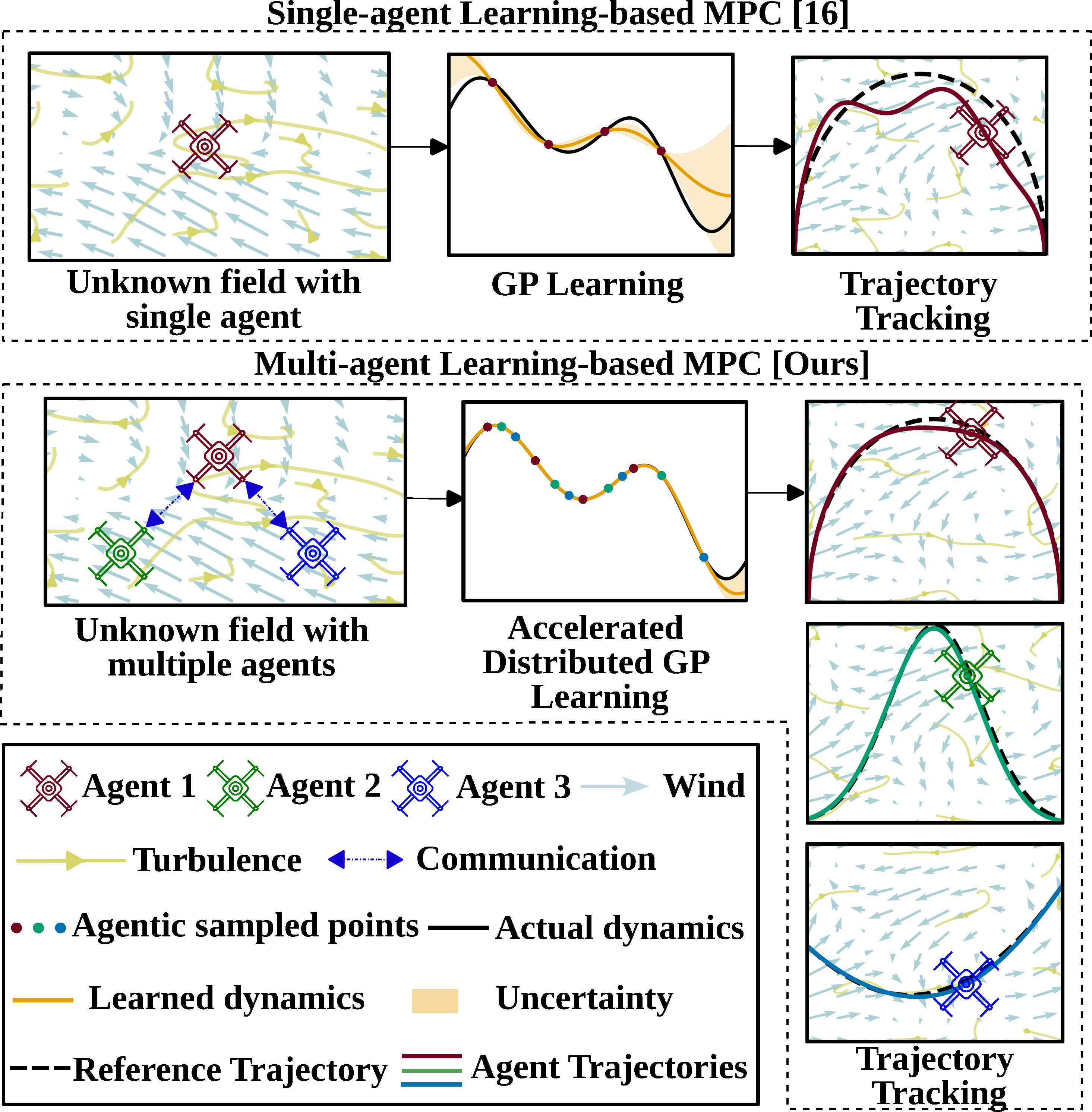}
	\centering
	\caption{
    Collaborative learning and control in distributed GP-based MPC. 
    }
	\label{fig:concept}\vspace{-.5cm}
\end{figure}

Model Predictive Control (MPC) provides a principled framework for solving multi-agent control problems 
with a finite-horizon 
optimal controller subject to 
system and coupling constraints. 
Current distributed MPC techniques 
successfully 
provide coordination and control policies for agents under individual and interaction constraints~\cite{fedele2023distributed, shorinwa2023distributed}. They also offer guarantees related to recursive feasibility and stability in the presence of bounded disturbances and asynchronous communication~\cite{dubied2025robust}. However, the performance of MPC 
depends on the 
accuracy of the underlying 
model. 
Model mismatches 
lead to degraded tracking and 
constraint violations, 
motivating the integration of learning into MPC.

Learning-based MPC incorporates data-driven models to adapt to unknown or time-varying dynamics~\cite{hewing2020learning}. 
In multi-agent systems, distributed learning 
approaches improve performance by leveraging local observations across agents~\cite{dai2020distributed, zhong2024learning}. However, 
many existing methods 
either lack uncertainty quantification or rely on centralized training, limiting scalability and safety guarantees~\cite{jang2020multi}. 
Gaussian process (GP) regression~\cite{rasmussen2006gaussian} is a non-parametric Bayesian modeling approach that can learn the unknown residual dynamics 
while facilitating non-conservative uncertainty bounds. 
This led to rapidly growing research on GP-MPC~\cite{kocijan2005gaussian, cao2017gaussian, hewing2019cautious, dubied2025robust}, where GP models learn the residual dynamics, and their predictive mean and variance are incorporated into the MPC optimization scheme for uncertainty-aware constraint satisfaction. 
In~\cite{scampicchio2025gaussian}, the authors highlight the enhanced performance of GP-MPC under uncertainty while also presenting key challenges, such as scalable GP inference with real-time MPC, structured uncertainty propagation along the prediction horizon, and safety guarantees through chance constraints. 

In multi-agent systems, existing GP-based controllers focus on single-agent control within a multi-agent scenario~\cite{baltussen2025online}, while others often employ learning methods that produce locally accurate but globally inconsistent GP models~\cite{lederer2022cooperative}. In both cases, complex inter-agent interactions needed for coordination are not captured. 
For scalability, the distributed GP-MPC method presented in~\cite{le2020gaussian} leveraged sequential convex programming and the alternating direction method of multipliers (ADMM) for cooperative control by distributing data and computation among agents while obeying probabilistic constraint satisfaction under learned residual dynamics. Recent works on distributed GP training and prediction 
in centralized and decentralized networks have demonstrated that sharing information across agents leads to enhanced accuracy and precise uncertainty quantification of GP models~\cite{kontoudis2024scalable, kontoudis2025multi}. We aim to integrate 
these distributed GP capabilities 
in a multi-agent MPC framework that explicitly accounts for predictive uncertainty in the control loop. 

\textit{Contribution}: 
First, we formulate a distributed Gaussian Process-based Model Predictive Control (DGP-MPC) method for multi-agent systems under uncertainty, supporting both centralized and decentralized 
networks. The proposed method integrates distributed GP learning and prediction aggregation into the MPC loop. We 
introduce a two-layer asynchronous coupled architecture that 
separates distributed GP learning from time-critical control. This mechanism 
allows agents to update global models intermittently while maintaining high-frequency MPC execution, ensuring real-time feasibility. Second, we provide theoretical guarantees on uncertainty reduction in multi-agent systems using distributed GP aggregation. In particular, we prove that the aggregated predictive uncertainty is reduced relative to local models under mild information conditions. 


\section{Problem Formulation}
In this section, we present the uncertain multi-agent system dynamics, discuss the cautious MPC and distributed GP learning frameworks, and state the problem. 

\subsection{{System Dynamics}}
Let a homogeneous discrete-time nonlinear multi-agent system with $M$ agents indexed by $m\in \{1, \hdots, M\}$ be,
\begin{equation}\label{eqn:sysdyn}
    \boldsymbol{x}_m^{(k+1)} = f(\boldsymbol{x}_m^{(k)}, \boldsymbol{u}_m^{(k)}) + \boldsymbol{B}( g_m(\boldsymbol{x}_m^{(k)}, \boldsymbol{u}_m^{(k)}) + \boldsymbol{w}_m^{(k)}),
\end{equation}
where $\boldsymbol{x}_m^{(k)} \in \mathbb{R}^{n_x}$ and $\boldsymbol{u}_m^{(k)} \in \mathbb{R}^{n_u}$ are the state and control input for agent $m$ at time step $k$, respectively.  For all agents $m$, $f: \mathbb{R}^{n_x} \times \mathbb{R}^{n_u} \to \mathbb{R}^{n_x}$ is the common nominal dynamics (i.e., homogeneous multi-agent system), $g_m: \mathbb{R}^{n_x} \times \mathbb{R}^{n_u} \to \mathbb{R}^{D}$ the unknown residual dynamics arising from unmodeled physics, parametric mismatches, interactions with the environment or other agents with~$D\leq n_x$. 
The matrix $\boldsymbol{B}\in \mathbb{R}^{n_x \times D}$ maps the learned GP model into the state space, 
i.e., $\boldsymbol{B}$ determines which states are affected by the unknown dynamics. An i.i.d. process noise is added $\boldsymbol{w}_m^{(k)} \sim \mathcal{N}(0, \Sigma_{\boldsymbol{w}})$ 
with covariance 
$\Sigma_{\boldsymbol{w}}\in \mathbb{R}^{D \times D}$. 
Each agent $m$ is subject to state and control input constraints $\boldsymbol{x}_m^{(k)} \in \mathcal{X}_m \subseteq \mathbb{R}^{n_x}$, $\boldsymbol{u}_m^{(k)} \in \mathcal{U}_m\subseteq \mathbb{R}^{n_u}$. 
We consider 
bounded constraints as a set of $C$ inequalities, 
\begin{equation}\label{eqn:sysconstraint}
    h^c_m (\boldsymbol{x}^{(k)}_m, \boldsymbol{u}^{(k)}_m) \leq 0,  \quad c= 1,\hdots, C, 
\end{equation}
where $h^c_m$ denotes nonlinear state and input constraints, 
e.g., 
actuator limits and workspace boundaries. For the feasibility of the system, we make the following assumptions.
\begin{assumption}[Regularity of Dynamics]\label{assumption:lipschitz}
    For all agents $m$, the nominal dynamics $f$ and unknown residual dynamics $g_m$ are locally Lipschitz continuous. 
\end{assumption}
\begin{assumption}[State Availability]\label{assumption:availability}
    Each agent has 
    access to its current state $\boldsymbol{x}^{(k)}_m$ and control input $\boldsymbol{u}^{(k)}_m$ without any measurement noise.
\end{assumption}

Assumption~\ref{assumption:lipschitz} supports locally well-defined system dynamics. Assumption~\ref{assumption:availability} simplifies the control problem by assuming 
perfect state information. 

\subsection{{Cautious Model Predictive Control}}
The uncertainty 
of the learned residual model~$\hat{g}_m$ 
and the process noise~$\boldsymbol{w}^{(k)}_m$ lead to infeasible 
deterministic constraint satisfaction. Thus, we modify the Cautious MPC~\cite{hewing2019cautious},  by framing the safety requirements~\eqref{eqn:sysconstraint} 
as individual chance constraints,
\begin{equation}\label{eqn:probconstraint}
    \mathbb{P}\!\left(h_m^c\!\left(\boldsymbol{x}_m^{(k)},\boldsymbol{u}_m^{(k)}\right)\leq 0\right) \geq 1-\delta_c, \quad \forall c \in \{1,\ldots,C\},
\end{equation}
where $\delta_c \in (0, 1)$ is the 
allowable violation probability of individual constraint $c$. Each agent $m$ has a dual objective: (i) track a reference trajectory $\boldsymbol{x}^{\textrm{ref}}_{m}$; and (ii) improve the model of the unknown residual dynamics~$\hat{g}_m$ through 
Gaussian process (GP) learning. 
The resulting control should adhere to the system dynamics~\eqref{eqn:sysdyn} while 
reducing the tracking error 
and 
satisfying the 
constraints~\eqref{eqn:probconstraint}.

\textit{1) Gaussian Process Residual Learning:}
The unknown residual dynamics $g_m$ are inferred using $D$ independent GP models. For each agent $m$, we formulate $D$ zero-mean GPs 
using as input the augmented state $\boldsymbol{z}_m = [\boldsymbol{x}_m^{\intercal}, \boldsymbol{u}_m^\intercal]^{\intercal} \in \mathbb{R}^{n_z}$, $n_z=n_x+n_u$. 
A single GP is formulated for each dimension $d=1,\ldots, D$ of the residual dynamics $\hat{g}_{m,d}(\boldsymbol{z}_m) \sim \mathcal{GP}(0, \kappa_{m,d}(\boldsymbol{z}_m, \boldsymbol{z}_m^{\prime}))$ with $\kappa_{m,d}$ covariance. We omit the subscript $d$ from the following equations 
as structurally identical operations are performed independently for each of the $D$ output dimensions. 
We select the 
separable squared exponential (SSE) as the covariance function, 
\begin{equation*}
    \kappa_{m}(\boldsymbol{z}_m, \boldsymbol{z}_m^{\prime}) = \sigma^{2}_{f,m} \exp \left\{ -\frac{1}{2} \sum_{q=1}^{n_z} \frac{(z^q_{m} - z_{m}^{q \,\prime})^2}{(\ell_{m}^q)^2} \right\},
\end{equation*}
where $\sigma^{2}_{f,m}$ is the signal variance 
and~$\ell_{m}^q >0$ the lengthscale hyperparameter corresponding to the $q^{\textrm{th}}$ input dimension. 
Each agent $m$ maintains $D$ local datasets $\{\mathcal{D}_m^d\}_{d=1}^{D} = \{(\boldsymbol{Z}_{m}, \boldsymbol{Y}_{m}^{d})\}_{d=1}^{D}$, 
where $\boldsymbol{Z}_m = \{\boldsymbol{z}_{m}^n\}_{n=1}^{N_m} \in \mathbb{R}^{n_z \times N_m}$, $\boldsymbol{Y}_{m}^{d} = \{{y}_{m}^{n,d}\}_{n=1}^{N_m} \in \mathbb{R}^{N_m}$, and $N_m$ the dataset size. All $d$ datasets have the same inputs $\boldsymbol{Z}_{m}$, but different outputs $\boldsymbol{Y}_{m}^d$. 
The outputs for all $D$ GPs at iteration $n$ correspond to step~$k$ 
and are generated by $\boldsymbol{y}_m^{n}= \boldsymbol{B}^{\dagger}(\boldsymbol{x}_m^{n+1} - f(\boldsymbol{x}_m^n, \boldsymbol{u}_m^n))$, 
where $\boldsymbol{y}_m^{n} = \{ {y}_m^{n,d} \}_{d=1}^{D} \in \mathbb{R}^{D}$ is the observation (or output) and $\boldsymbol{B}^{\dagger}$ the pseudo-inverse of the known 
$\boldsymbol{B}$. 

The GP hyperparameters $\boldsymbol{\theta}_m$  
are determined for each 
dimension by minimizing the negative 
log-likelihood 
$\mathcal{L}_m$ 
up to additive~constants,
\begin{equation*} \label{eqn:loglikelihood}
    \boldsymbol{\hat{\theta}}_m 
    = 
    \arg\min_{\boldsymbol{\theta}_m}  \, \left\{
    \boldsymbol{Y}_m^\intercal \boldsymbol{C}^{-1}_{m} \boldsymbol{Y}_m + \log \vert\boldsymbol{C}_{m}\vert \right\},
\end{equation*}
where $\boldsymbol{{\theta}}_m = [\boldsymbol{\ell}_m, \sigma_{f,m}, \sigma_{\epsilon,m}]^{\intercal}\in \mathbb{R}^{n_z+2}$ is the estimate~of the hyperparameters, $\boldsymbol{C}_{m}^{-1}= \left(\boldsymbol{K}_{m} + \sigma_{\epsilon,m}^2 I_{N}\right)^{-1} \in \mathbb{R}^{N_m \times N_m}$ is the covariance matrix with $\boldsymbol{K}_{m} = \kappa_{m}(\boldsymbol{Z}_m,\boldsymbol{Z}_m)$ the kernel matrix. For 
each dimension, the local mean and variance of agent $m$ 
at test input 
$\boldsymbol{z}_{*}$ yields, 
\begin{align}\label{eq:local_mean}
    \mu_{m}(\boldsymbol{z}_*) &= \kappa_{*N}^\intercal \boldsymbol{C}_{m}^{-1} \boldsymbol{Y}_{m}, \\  \label{eq:local_variance}
    \sigma^2_{m}(\boldsymbol{z}_*) &= \kappa_{**} - \kappa_{*N}^\intercal \boldsymbol{C}_{m}^{-1} \kappa_{*N},
\end{align}
where 
$\kappa_{*N} = \kappa_{m}(\boldsymbol{z}_*,\boldsymbol{Z}_m)\in \mathbb{R}^{N_m}$ 
and $\kappa_{**} = \kappa_{m}(\boldsymbol{z}_*,\boldsymbol{z}_*)\in \mathbb{R}$. 
We stack all $D$ independent GPs with mean~\eqref{eq:local_mean} and variance~\eqref{eq:local_variance} to infer the unknown residual dynamics~$\hat{g}_m(\boldsymbol{z}_*) \sim \mathcal{N} (\boldsymbol{\mu}_m(\boldsymbol{z}_*),\Sigma_m(\boldsymbol{z}_*) )$ with stacked mean and variance, 
\begin{align}
\boldsymbol{\mu}_m(\boldsymbol{z}_*) &= [\mu_{m,1}(\boldsymbol{z}_*), \mu_{m,2}(\boldsymbol{z}_*), \ldots,\mu_{m,D}(\boldsymbol{z}_*)]^\intercal, \label{eqn:agentmu} \\
\Sigma_m(\boldsymbol{z}_*) &= \text{diag}(\sigma^2_{m,1}(\boldsymbol{z}_*), \sigma^2_{m,2}(\boldsymbol{z}_*),\ldots, \sigma^2_{m,D}(\boldsymbol{z}_*)). \label{eqn:agentvariance}
\end{align}

\textit{2) Uncertainty-Aware Chance-Constrained Optimization:} The 
posterior distributions for all agents with individual mean~\eqref{eqn:agentmu} and variance~\eqref{eqn:agentvariance} are aggregated to $\boldsymbol{\mu}_{\textrm{agg}}$ and $\Sigma_{\textrm{agg}}$, and incorporated into 
cautious MPC at time step $t$ with horizon ${H}$ as follows, 
\begin{subequations} \label{eqn:cautiousmpcopt}
\begin{align}
\min_{\boldsymbol{u}^{[0:{H}-1]}_m} \, \sum_{a=0}^{{H}-1} \Bigg\{ \|\boldsymbol{x}^{(a)}_m - \boldsymbol{x}^{\textrm{ref}}_m\|^2_Q &+ \|\boldsymbol{u}^{(a)}_m\|^2_R \nonumber
\Bigg\} \\+ \|\boldsymbol{x}^{({H})}_m &- \boldsymbol{x}^{\textrm{ref}}_m\|^2_{Q_f}, \label{eqn:cost} \\
\text{s.t.} \quad \boldsymbol{x}^{(a+1)}_m = f(\boldsymbol{x}^{(a)}_m, \boldsymbol{u}^{(a)}_m) &+ \boldsymbol{B}\boldsymbol{\bar{\mu}}^{(t)}_{\textrm{agg}}
, \label{eqn:dyn_constraint} \\
\Sigma_{\boldsymbol{x},m}^{(a+1)}=A_m^{(a)}\Sigma_{\boldsymbol{x},m}^{(a)}{A_m^{(a)}}^{\intercal}+G_m^{(a)}&\bar{\Sigma}^{(t)}_{\textrm{agg}}{G_m^{(a)}}^{\intercal}, \label{eqn:state_cov_propagation} \\
h^c_m(\boldsymbol{x}^{(a)}_m, \boldsymbol{u}^{(a)}_m) + 
r_c(\Sigma^{(a)}_{\boldsymbol{x},m})
&\leq {0}, \label{eqn:chance_constraint} \\
\boldsymbol{u}_{\min} \leq \boldsymbol{u}^{(a)}_m \leq \boldsymbol{u}_{\max}&, \label{eqn:control_constraint} \\
\boldsymbol{x}^{(0)}_m = \boldsymbol{x}_m(t),\quad \Sigma_{\boldsymbol{x},m}^{(0)}&=0, \label{eqn:initial_constraint}
\end{align}%
\end{subequations}%
where $\|\boldsymbol{x}\|_{{Q}} = \boldsymbol{x}^{\intercal}\boldsymbol{Q}\boldsymbol{x}$ with $\boldsymbol{Q}\succeq 0$ and~$\boldsymbol{R}\succ 0$. Matrices 
$\boldsymbol{Q}$ and~$\boldsymbol{R}$ penalize the state and control, 
$\Phi^{-1}$ is the quantile function of a Gaussian distribution, and $\{\boldsymbol{x}^{(a)}_m\}^{H-1}_{a=0}$ is estimated using optimal control sequence from $t-1$, i.e., shifted trajectory.
The residual mean $\boldsymbol{\bar{\mu}}^{(t)}_{\textrm{agg}}$ and covariance $\bar{\Sigma}^{(t)}_{\textrm{agg}}$ are cached at time $t$ and held fixed over the horizon. \eqref{eqn:state_cov_propagation} represents the first-order state covariance propagation~\cite{hewing2019cautious} using the cached residual covariance, where $A_m^{(a)}\in \mathbb{R}^{n_x \times n_x}$ linearizes the nominal discrete dynamics along the shifted trajectory and $G_m^{(a)}\in \mathbb{R}^{n_x\times D}$ maps the residual covariance to state covariance. For scalar tightening bound on state $x_i$, $r_c=\Phi^{-1}(1-\delta_c)\sqrt{[\Sigma_{\boldsymbol{x},m}^{(a)}]_{x_ix_i}}$ and for planar position tightening bounds, $r_c=\sqrt{\chi_2^2(1-\delta_c)\lambda_{\max}(\Sigma_{\boldsymbol{p},m}^{(a)})}$ with $\chi_2^2(1-\delta_c)$ denoting the $(1-\delta_c)$-quantile of the chi-squared distribution with two degrees of freedom and $\Sigma_{\boldsymbol{p},m}^{(a)}$ the position block in $\Sigma_{\boldsymbol{x},m}^{(a)}$.

Note that the probabilistic 
constraints~\eqref{eqn:probconstraint} are 
intractable. 
Since we consider the residual dynamics and noise to be Gaussian, the predictive 
distribution becomes Gaussian. Moreover, if the constraint function $h^c_{m}$ is assumed to be affine w.r.t. the state, the constraint values are Gaussian random variables. This 
allows the reformulation of probabilistic chance constraints~\eqref{eqn:probconstraint} as deterministic second-order cone constraints~\eqref{eqn:chance_constraint}. 
The deterministic formulation adaptively tightens the constraints, i.e., in regions with high model mismatch, the feasible set shrinks, forcing the agent to maintain larger 
margins. 
If the constraint is nonlinear, a first-order Taylor approximation is used to preserve 
Gaussianity. 


\subsection{Distributed Gaussian Process Learning}
In distributed GPs, 
multiple agents are assigned to local datasets and learn local GP models. 
The predictive distributions of the local GP models are then aggregated. 
\begin{assumption}[Graph]
    The multi-agent system is represented by an undirected graph $\mathcal{G} = (\mathcal{V}, \mathcal{E})$, where $\mathcal{V} = \{1, \dots, M\}$ is the set of agents and $\mathcal{E} \subseteq \mathcal{V} \times \mathcal{V}$ the set of communication links. The graph is static and connected. 
\end{assumption}

Each agent $m$ maintains a local dataset $\mathcal{D}_m$ and trains a local GP model characterized by hyperparameters $\boldsymbol{\theta}_m$. To enable global predictions, agents coordinate under two communication networks: i) Centralized, where a central server communicates with every local agent $m$; and ii) Decentralized, where local agents $m$ exchange information only with their neighbors $\mathcal{A}_m = \{v_p \in \mathcal{V} \mid (v_m,v_p)\in \mathcal{E}  \}$.

\textit{1) Distributed GP Training:} 
The agents solve a distributed optimization problem by making the independence assumption. This allows for the approximation of the global log-likelihood function as the sum of the local log-likelihoods $\mathcal{L}\approx \sum_{m=1}^M\mathcal{L}_m$. In centralized topologies, a central node computes the consensus variable and broadcasts updates to all agents leading to factorized GP (fact-GP)~\cite{kontoudis2024scalable} and 
approximate proximal GP (apx-GP)~\cite{xie2019distributed}. 
In decentralized topologies, agents iteratively exchange local estimates with neighbors to reach 
agreement resulting in DEC-apx-GP 
\cite{kontoudis2024scalable}.

\textit{2) Distributed GP Prediction:} Provided local predictions~\eqref{eq:local_mean}, \eqref{eq:local_variance}, the global posterior is obtained by aggregation. 
We employ the robust Bayesian committee machine (rBCM)~\cite{deisenroth2015distributed} 
that combines local predictions using entropy-based weighting to compute a global estimate.  
The aggregation can be performed centrally in a server or in a decentralized manner using consensus protocols~\cite{kontoudis2025multi}.

The global posterior distribution computed through either centralized or decentralized approaches provides the predictive mean $\boldsymbol{\mu}_{\textrm{agg}}$ and variance $\Sigma_{\textrm{agg}}$. These 
are then used in~\eqref{eqn:cautiousmpcopt} 
to solve the multi-agent cautious MPC problem.

\subsection{Problem Statement}
Our work focuses on formulating distributed GP learning for multi-agent control. The primary objective is to enable uncertainty-aware control of multi-agent systems that balances the collective reduction of GP uncertainty with enhanced tracking performance and 
scalable operation.

\begin{problem}
    Formulate a Distributed GP-based MPC framework for controlling multi-agent systems in centralized and decentralized networks, while ensuring real-time execution and accurate learning of residual dynamics per agent.
\end{problem}


    

\section{Proposed Methodology} 
In this section, we propose a two-layer asynchronous coupled architecture that 
separates computationally expensive distributed learning from time-critical control. 
Each agent operates two parallel processes: a low-frequency Distributed Consensus Dynamics Learning (DCDL) layer (top block-Fig.~\ref{fig:method}) and a high-frequency Distributed Gaussian Process Model Predictive Control (DGP-MPC) layer (bottom block-Fig.~\ref{fig:method}). In DCDL, agents train local GP models 
and coordinate with other agents to reach consensus on hyperparameters and predictions, while 
the 
aggregated posterior is cached locally. 
In 
DGP-MPC, 
each agent retrieves the cached global posterior and solves a local cautious MPC problem at the control rate.

\subsection{Distributed Consensus Dynamics Learning}
\begin{figure}[!t]
	\includegraphics[width=.88\columnwidth]{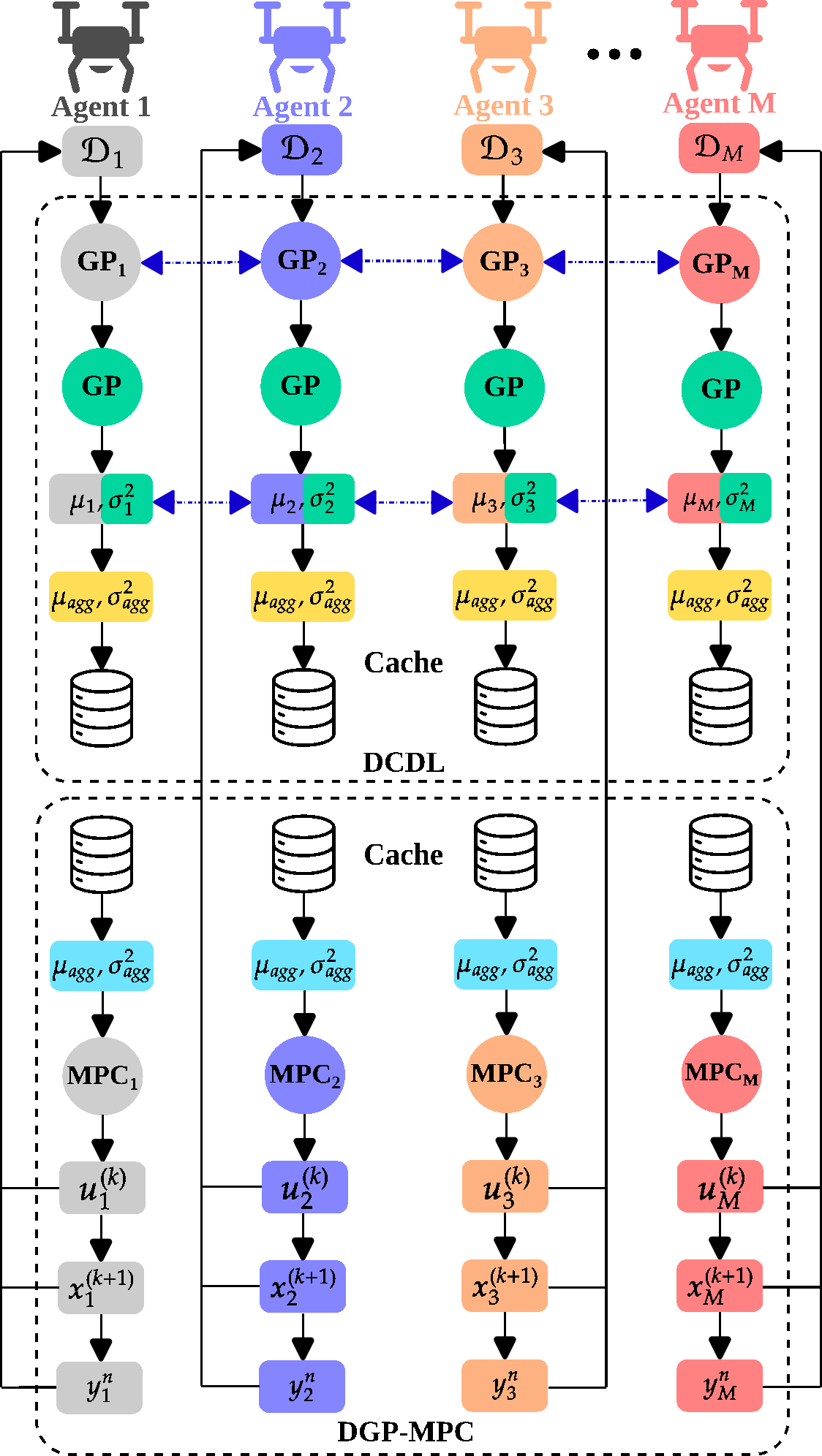}
	\centering
	\caption{Two-layer asynchronous coupled architecture of the proposed Distributed Gaussian process-based MPC (DGP-MPC). The upper layer, Distributed Consensus Dynamics Learning (DCDL), performs distributed GP training and aggregated prediction to compute a global posterior. The bottom layer (DGP-MPC) operates at the higher control rate. 
    }
	\label{fig:method}\vspace{-.6cm}
\end{figure}

The Distributed Consensus Dynamics Learning (DCDL) layer operates as an asynchronous background process that continuously refines a global GP model of the residual dynamics $g_m$. As depicted in the upper block of Fig.~\ref{fig:method}, each agent maintains a local dataset and computes local GP models, which are then coordinated across the network to obtain a globally consistent posterior. Algorithm~\ref{alg:learning_dcdl} outlines the DCDL procedure. 
Once receiving a learning trigger from the control layer, agents train local GPs using the alternating direction method of multipliers (ADMM), either centrally or decentralized. Then, the agents aggregate the resulting predictive means and variances using the robust Bayesian committee machine (rBCM) and cache the global posterior for DGP-MPC.
DCDL is initialized with GP hyperparameters locally optimized from each agent's data.

In the centralized topology, each agent $m$ computes locally its GP hyperparameters $\boldsymbol{\theta}_{m}$ and dual variable $\boldsymbol{p}_{m}$ for all $D$ independent GPs and transmit these values to the central server. The central node 
computes the consensus variable~$\boldsymbol{\zeta}$. The consensus variable $\boldsymbol{\zeta}$ is transmitted to all agents and 
the agents compute the gradients of their marginal log-likelihood loss function $\nabla \mathcal{L}_m(\boldsymbol{\zeta})$, resulting in an updated $\boldsymbol{\theta}_m$ and $\boldsymbol{p}_m$. This forms the iteration scheme of the distributed consensus ADMM of the approximate proximal GP (apx-GP) training~\cite{xie2019distributed}. The 
updates of $\boldsymbol{\theta}_m$, $\boldsymbol{p}_m $, and $\boldsymbol{\zeta}$ for $s^{\text{th}}$ iteration with penalty $\rho$ and Lipschitz constant $L_m$ yield, 
\begin{subequations}\label{eqn:apx}
\begin{align}
    \boldsymbol{\zeta}^{(s+1)} &= \frac{1}{M} \sum^{M}_{m=1} \left( \boldsymbol{\theta}^{(s)}_{m} + \frac{1}{\rho} \, \boldsymbol{p}^{(s)}_{m} \right),\\
    \boldsymbol{\theta}^{(s+1)}_m &= \boldsymbol{\zeta}^{(s+1)}- \frac{1}{\rho + L_m}\left(\nabla \mathcal{L}_m(\boldsymbol{\zeta}^{(s+1)}) + \boldsymbol{p}^{(s)}_m\right),\\
    \boldsymbol{p}^{(s+1)}_m &= \boldsymbol{p}^{(s)}_m + \rho \left(\boldsymbol{\theta}^{(s+1)}_m - \boldsymbol{\zeta}^{(s+1)}\right).
\end{align}
\end{subequations}

In the decentralized topology, each agent shares its local hyperparameter vector $\boldsymbol{\theta}_m$ and dual variable $\boldsymbol{p}_m$ to its neighbors $\mathcal{A}_m$. Each agent implements the decentralized apx-GP (DEC-apx-GP) training~\cite{kontoudis2024scalable}, yielding a network-wide consensus on GP hyperparameter vector $\boldsymbol{\theta}$, 
\begin{subequations}\label{eqn:decapx}
\begin{align}
    \boldsymbol{p}^{(s+1)}_m &= \boldsymbol{p}^{(s)}_m + \rho \sum_{j \in \mathcal{A}_m} (\boldsymbol{\theta}^{(s)}_m - \boldsymbol{\theta}^{(s)}_j),\\
    \boldsymbol{\theta}^{(s+1)}_m &= \frac{1}{L_m + 2\text{card}(\mathcal{A}_m)\rho} \left( \rho \sum_{j \in \mathcal{A}_m} \boldsymbol{\theta}^{(s)}_j - \nabla_{\boldsymbol{\theta}} \mathcal{L}_m(\boldsymbol{\theta}^{(s)}_m)  \right.\nonumber\\
    & \,\ \left.+ (L_m + \text{card}(\mathcal{A}_m)\rho)\boldsymbol{\theta}^{(s)}_m - \boldsymbol{p}^{(s+1)}_m \right),
\end{align}
\end{subequations}%
where $\text{card}(\mathcal{A}_m)$ denotes the number of neighbors. 

\begin{algorithm}[!t]
\caption{DCDL} 
\label{alg:learning_dcdl}
\textbf{Input:} $\{\boldsymbol{Z}_m, \mathcal{A}_m, L_m
\}^M_{m=1}$, $\{\{\boldsymbol{Y}_m^d\}_{d=1}^D\}_{m=1}^M$, $\rho$, $s^{\text{max}}$, $\varepsilon$ 
\textbf{Output:} $\boldsymbol{\mu}_{\text{agg}}, {\Sigma}_{\text{agg}}$
\begin{algorithmic}[1]
\State \textbf{Initialize:} $\{\{\boldsymbol{\theta}_{m,d}^{(0)}, \boldsymbol{p}_{m,d}^{(0)}\}^{D}_{d=1}\}^{M}_{m=1}$
\While{\texttt{DGP-MPC} not terminated}
    \State Wait for learning signal from \texttt{DGP-MPC} 
    
    \algstore{myalg}
\end{algorithmic}

\vspace{0.1em}
\noindent\fbox{%
\begin{minipage}{\dimexpr\linewidth-2\fboxsep-2\fboxrule\relax}
\begin{algorithmic}[1]
    \algrestore{myalg}
    \Statex \textit{\textbf{\underline{Centralized}:}}
    \For{$m = 1, \ldots, {M}$ \textbf{in PARALLEL}
    }
        \For{$d = 1, \ldots, {D}$ \textbf{in PARALLEL}
    }
            \State $\boldsymbol{\hat{\theta}}_{m,d} \gets \texttt{apx-GP}(\boldsymbol{p}^{(0)}_{m,d},\boldsymbol{\theta}^{(0)}_{m,d},\boldsymbol{Z}_{m},\boldsymbol{Y}_m^d,$
            \Statex $\qquad \qquad \qquad \qquad \qquad \qquad L_m,\rho,s^{\text{max}})$~\eqref{eqn:apx}
            \State ${\mu}_{m,d}, {\sigma}_{m,d}^2 \gets \texttt{GP}(\boldsymbol{Z}_m,\boldsymbol{Y}^{d}_m,\boldsymbol{\hat{\theta}}_{m,d})$~\eqref{eq:local_mean}, \eqref{eq:local_variance}
            \State $\mu_{\text{agg},d}, \sigma_{\text{agg},d}^{2} \gets \texttt{rBCM} (\mu_{m,d}, \sigma_{m,d}^2)$\eqref{eq:mean_rbcm}\eqref{eq:variance_rbcm}
        \EndFor
    \EndFor
    \algstore{myalg}
\end{algorithmic}
\end{minipage}%
}
\vspace{0.3em}

\vspace{0.3em}
\noindent\fbox{%
\begin{minipage}{\dimexpr\linewidth-2\fboxsep-2\fboxrule\relax}
\begin{algorithmic}[1]
    \algrestore{myalg}
    \Statex \textit{\textbf{\underline{Decentralized}:}}
    \For{$m = 1, \ldots, M$ \textbf{in PARALLEL}}
        \For{$d = 1, \ldots, D$ \textbf{in PARALLEL}}
            \State $\boldsymbol{\hat{\theta}}_{m,d} \gets$ \texttt{DEC-apx-GP}($\boldsymbol{p}^{(0)}_{m,d}$, $\boldsymbol{\theta}^{(0)}_{m,d}$, $\boldsymbol{Z}_m$,
            \Statex \qquad \qquad \qquad \qquad \qquad $\boldsymbol{Y}_m^d$, $\mathcal{A}_m$, $L_m$, $\rho$, $s^{\text{max}}$)~\eqref{eqn:decapx}

            \State ${\mu}_{m,d}, {\sigma}_{m,d}^2 \gets \texttt{GP}(\boldsymbol{Z}_m,\boldsymbol{Y}^{d}_m,\boldsymbol{\hat{\theta}}_{m,d})$~\eqref{eq:local_mean}, \eqref{eq:local_variance}
            \State $\mu_{\text{agg},d}$, $\sigma_{\text{agg},d}^{2} \gets$\texttt{DEC-rBCM}($\mu_{m,d}$, $\sigma_{m,d}^2$, 
            \Statex \qquad \qquad \qquad \qquad \qquad \qquad \qquad 
            $\mathcal{A}_m$, $s^{\text{max}}$, $\varepsilon$) 
        \EndFor
    \EndFor
    \algstore{myalg}
\end{algorithmic}
\end{minipage}%
}
\vspace{0.1em}

\begin{algorithmic}[1]
    \algrestore{myalg}
    \State $\boldsymbol{\mu}_{\text{agg}} = [\mu_{\text{agg},1}, \ldots, \mu_{\text{agg},D}]^{\intercal}$
        \State ${\Sigma}_{\text{agg}} = \text{diag}(\sigma_{\text{agg},1}^{2}, \ldots, \sigma_{\text{agg},D}^{2})$
    \State Signal completion to \texttt{DGP-MPC} 
\EndWhile
\end{algorithmic}
\end{algorithm}

Once the ADMM converges~\eqref{eqn:apx}, \eqref{eqn:decapx}, each agent $m$ obtains a global hyperparameter $\boldsymbol{\hat{\theta}}_m$ for every $d$ independent GP (Alg.~\ref{alg:learning_dcdl}-[line 6, 13]). Next, the agents make local predictions on the next state and share them either to the central server or to their neighboring nodes, depending on the network topology (Alg.~\ref{alg:learning_dcdl}-[line 7, 14]). 
To aggregate local GP predictions, we employ the rBCM~\cite{deisenroth2015distributed}, 
\begin{align}\label{eq:mean_rbcm}
    \mu_{\textrm{rBCM}}( \boldsymbol{z}_*) &= \sigma_{\textrm{rBCM}}^2(\boldsymbol{z}_*)\sum_{m=1}^M \gamma_m \sigma_m^{-2}(\boldsymbol{z}_*)\mu_m(\boldsymbol{z}_*),\\\label{eq:variance_rbcm}
    \sigma_{\textrm{rBCM}}^{-2}( \boldsymbol{z}_*) &= \left(1-\sum_{m=1}^M\gamma_m\right)\sigma_{**}^{-2}+ \sum_{m=1}^M \gamma_m \sigma_m^{-2}(\boldsymbol{z}_*) ,
\end{align}
where $\gamma_m = 0.5[\log \sigma_{**}^2 - \log \sigma_m^2(\boldsymbol{z}_*)]$ is the 
entropy reduction relative to the prior 
$\sigma_{**}^2 = \kappa_{**}+\sigma_{\epsilon}^2$. 
We opt for rBCM over grBCM~\cite{kontoudis2025multi} due to its lower communication overhead. In a centralized topology, aggregation is performed at the central server, while in a decentralized topology, 
the DEC-rBCM~\cite{kontoudis2025multi} employs discrete-time average 
consensus 
to replace the summations of~\eqref{eq:mean_rbcm},~\eqref{eq:variance_rbcm} (Alg.~\ref{alg:learning_dcdl}-[line 8, 15]). 

\begin{proposition}[Uncertainty Reduction under rBCM]\label{prop:uncertainty_reduction}
    Let $\{ \sigma_m^2(\boldsymbol{z}_*) \}_{m=1}^M$ be the local predictive variances  at the input $\boldsymbol{z}_*$, $\sigma_{**}^2$ be the prior variance, and $\sigma_{\textrm{rBCM}}^2(\boldsymbol{z}_*)$ be the rBCM aggregated variance. Then, the following bounds hold: 
    \begin{itemize}
        \item $\sigma_{\text{rBCM}}^2(\boldsymbol{z}_*) \le \sigma_{**}^2$.
        \item If information gain across all agents is sufficiently large, i.e., $\sum_m \gamma_m \ge 1$, then $\sigma_{\text{rBCM}}^2(\boldsymbol{z}_*) \le \max_m \sigma_m^2( \boldsymbol{z}_*)$.
        \item If the local dataset of the most confident agent $m^* = \arg\min_m \sigma_m^2( \boldsymbol{z}_*)$ is highly informative, i.e., $\gamma_{m^*} \ge 1$, then $\sigma_{\text{rBCM}}^2(\boldsymbol{z}_*) \le \min_m \sigma_m^2( \boldsymbol{z}_*)$.
    \end{itemize}

    \proof Note that $\sigma_m^{-2}( \boldsymbol{z}_*)>0$, $\sigma_{**}^{-2}>0$, and $\gamma_m\geq0$. 
    Since GP posterior variance satisfies $\sigma_m^{2}( \boldsymbol{z}_*)\leq\sigma_{**}^{2}$, the precision inequality $\sigma_m^{-2}( \boldsymbol{z}_*)-\sigma_{**}^{-2}\geq 0$. The rBCM precision~\eqref{eq:variance_rbcm} can be expressed as,
    \begin{align}
         \sigma_{\textrm{rBCM}}^{-2}( \boldsymbol{z}_*) &= \left(1-\sum_{m=1}^M\gamma_m\right)\sigma_{**}^{-2}+ \sum_{m=1}^M \gamma_m \sigma_m^{-2}(\boldsymbol{z}_*)\nonumber\\
         &=\sum_{m=1}^M\gamma_m\left(\sigma_m^{-2}(\boldsymbol{z}_*)-\sigma_{**}^{-2}\right)+\sigma_{**}^{-2}, \label{eq:rbcm_precision}
    \end{align}
    which implies $\sigma_{\textrm{rBCM}}^{-2}( \boldsymbol{z}_*)\geq\sigma_{**}^{-2}$. Subsequently the variance is bounded by  $\sigma_{\textrm{rBCM}}^{2}( \boldsymbol{z}_*)\leq\sigma_{**}^{2}$. 
    Let $\sigma_{\max}^2(\boldsymbol{z}_*) = \max_m \sigma_m^2( \boldsymbol{z}_*)$ and $\Gamma = \sum_m \gamma_m \ge 1$, then $\sigma_m^{-2}( \boldsymbol{z}_*) - \sigma_{**}^{-2} \ge \sigma_{\max}^{-2}( \boldsymbol{z}_*) - \sigma_{**}^{-2} \ge 0$. Thus, the rBCM precision yields, 
    \begin{align*}
        \sigma_{\text{rBCM}}^{-2}( \boldsymbol{z}_*) &\ge \sigma_{**}^{-2} + \Gamma\left(\sigma_{\max}^{-2}( \boldsymbol{z}_*) - \sigma_{**}^{-2}\right) \\
        &\ge \sigma_{\max}^{-2}( \boldsymbol{z}_*) \implies \sigma_{\text{rBCM}}^2( \boldsymbol{z}_*) \le \sigma_{\max}^2( \boldsymbol{z}_*).
    \end{align*}

    Now let $m^* = \arg\min_m \sigma_m^2(\boldsymbol{z}_*)$ and denote $\sigma_{\min}^2(\boldsymbol{z}_*) = \sigma_{m^*}^2(\boldsymbol{z}_*)$. Because $\sigma_m^{-2}(\boldsymbol{z}_*) - \sigma_{**}^{-2} \ge 0$ for all $ m$, dropping all non-negative terms $m \neq m^*$ from \eqref{eq:rbcm_precision} yields
    $ \sigma_{\text{rBCM}}^{-2}(\boldsymbol{z}_*) \ge \sigma_{**}^{-2} + \gamma_{m^*}\left(\sigma_{\min}^{-2} - \sigma_{**}^{-2}\right)$. With $\gamma_{m^*} \ge 1$, let $\gamma_{m^*} = 1 + \varrho$ for some $\varrho \ge 0$, then,
    \begin{align*}
        \sigma_{\text{rBCM}}^{-2} &\ge \sigma_{**}^{-2} + (1+\varrho)\left(\sigma_{\min}^{-2} - \sigma_{**}^{-2}\right) \nonumber \\
        &= \sigma_{\min}^{-2} + \varrho\left(\sigma_{\min}^{-2} - \sigma_{**}^{-2}\right) \ge \sigma_{\min}^{-2}, 
    \end{align*}
    which implies that $\sigma_{\text{rBCM}}^{2} \le \sigma_{\min}^{2}$. \QEDA
\end{proposition}

\begin{algorithm}[!t]
\caption{DGP-MPC}
\label{alg:DGP-MPC}
\textbf{Input:} $\{\boldsymbol{x}_m^{(0)}, \mathcal{A}_m,  L_m\}^{M}_{m=1}$, 
$f$, $T$, 
$\rho$, 
$s^{\text{max}}$, $\varepsilon$\\
\textbf{Output:} $\{\boldsymbol{x}_m^{[0:T]}, \boldsymbol{u}_m^{[0:T-1]}\}^{M}_{m=1}$
\begin{algorithmic}[1]
\State \textbf{Initialize:} 
$\boldsymbol{\mu}^{(0)}_{\text{agg}}, {\Sigma}^{(0)}_{\text{agg}}$ 
\State Launch 
\texttt{DCDL} 
thread in \textbf{PARALLEL}
\State Generate reference trajectory $\boldsymbol{r}_{m}$
\For{$t = 0$ to $T$}
    \For{$m = 1, \ldots, M$ \textbf{in PARALLEL}}
        \State $(\boldsymbol{\bar{\mu}}_{\textrm{agg}}, \bar{\Sigma}_{\textrm{agg}}, \Sigma^{[t, t+H]}_{\boldsymbol{x},m}) \gets$ \texttt{StateCovProp}$(\boldsymbol{x}^{(t)}_m,$ 
        \Statex \qquad \qquad \qquad $\{\boldsymbol{x}_m, \boldsymbol{u}_m\}^{(t-1)}, \boldsymbol{\mu}^{(\text{cache)}}_{\text{agg}}, {\Sigma}^{(\text{cache})}_{\text{agg}})$ \label{alg:propagation} \Comment{\eqref{eqn:state_cov_propagation}} 
        \State $\boldsymbol{u}_m^{(t)} \gets \texttt{CautiousMPC}(\boldsymbol{x}^{(t)}_m, \boldsymbol{r}^{(t)}_m,$
        \Statex \qquad \qquad \qquad \qquad \qquad \quad $\boldsymbol{\bar{\mu}}_{\textrm{agg}}, \bar{\Sigma}_{\textrm{agg}}, \Sigma^{[t, t+H]}_{\boldsymbol{x},m})$  \Comment{\eqref{eqn:cautiousmpcopt}}
        \State $\boldsymbol{y}_m = \boldsymbol{B}^{\dagger}(\boldsymbol{x}_m^{(t+1)} - f(\boldsymbol{x}_m^{(t)}, \boldsymbol{u}_m^{(t)}))$
        \State $\boldsymbol{Z}_m \gets (\boldsymbol{x}_m^{(t)}, \boldsymbol{u}_m^{(t)}); \quad \{\boldsymbol{Y}^{d}_m\}^{D}_{d=1} \gets \boldsymbol{y}_m$
        \If{all agents reach close to their goals}
            \State early termination
        \EndIf
    \EndFor
    \State \textbf{Background:}
    \State $\boldsymbol{\mu}^{(\text{cache})}_{\text{agg}}, {\Sigma}^{(\text{cache})}_{\text{agg}} \gets$ \texttt{DCDL}($\{\boldsymbol{Z}_m, \mathcal{A}_m, L_m\}^M_{m=1}$, 
    \Statex \qquad \qquad \qquad \qquad $\{\{\boldsymbol{Y}^{d}_m\}^{D}_{d=1}\}^{M}_{m=1}$, $\rho$, $s^{\text{max}}$, $\varepsilon$)
\EndFor
\end{algorithmic}
\end{algorithm}

Proposition~\ref{prop:uncertainty_reduction} shows that the rBCM 
 reduces predictive variance relative to individual models in regions with sufficient information. This reduction in predictive uncertainty directly decreases the constraint tightening term~\eqref{eqn:chance_constraint}. 

\begin{figure}[!t]
	\includegraphics[width=\columnwidth]{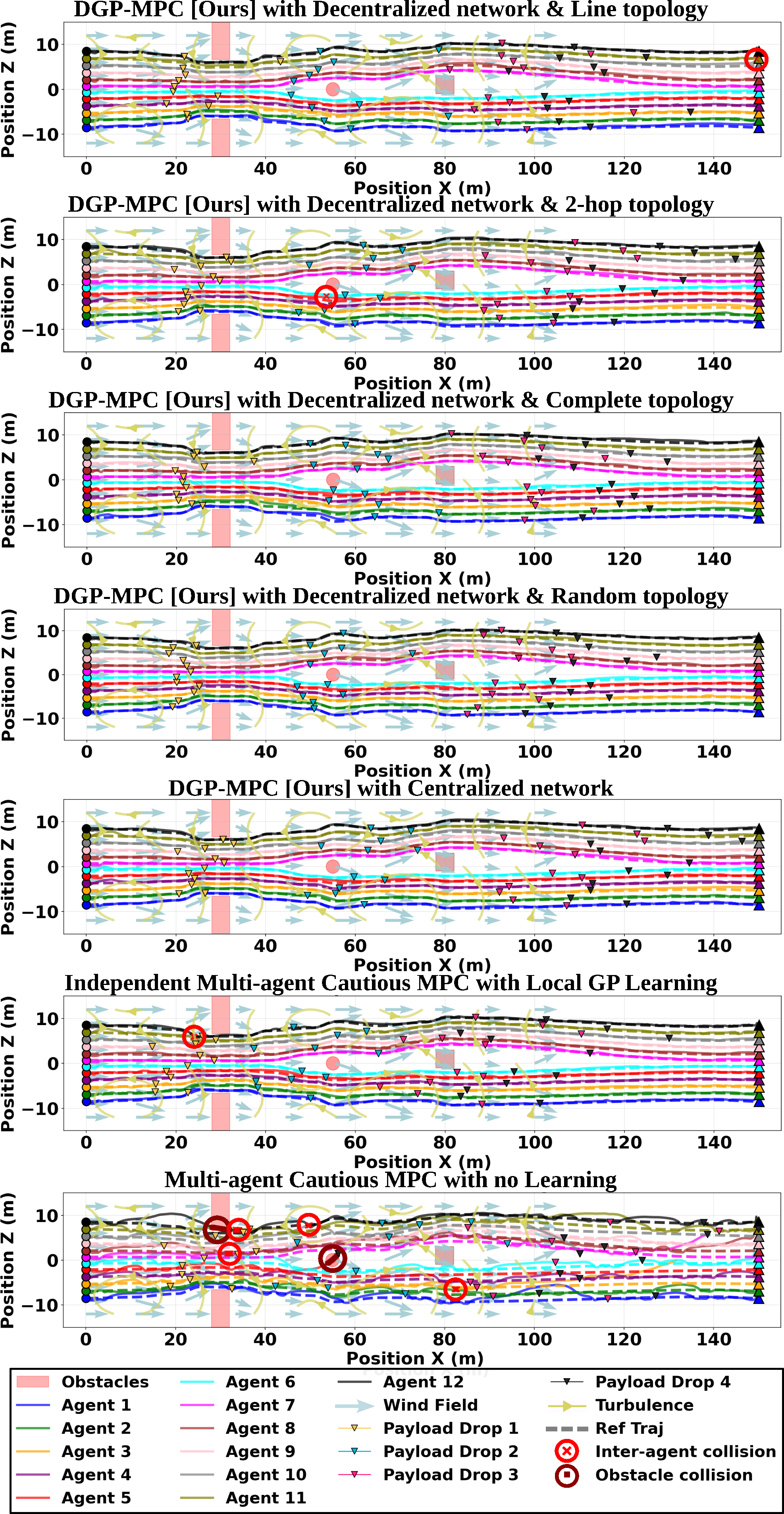}
	\centering
	\caption{Agent trajectories under different control strategies in a constrained environment with $M=12$. We present the \textbf{worst} performing runs for all approaches. Multi-agent Cautious MPC without learning 
    failed 
    in every run.}
	\label{fig:scenario}\vspace{-0.6cm}
\end{figure}

\begin{figure}[!t]
	\includegraphics[width=\columnwidth]{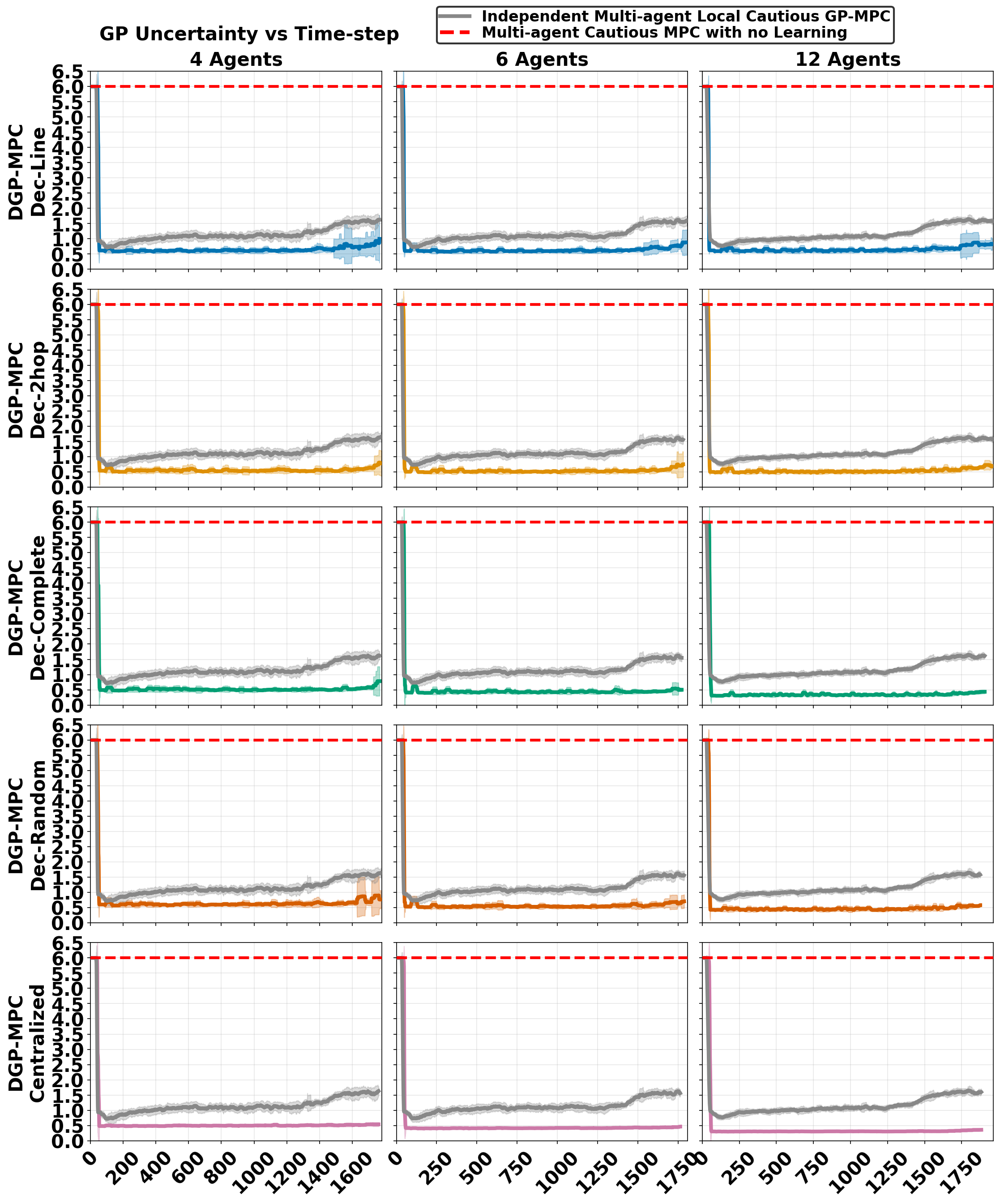}
	\centering
	\caption{GP predictive uncertainty over time, across 20 random-seeded runs. 
    }
	\label{fig:gpuncertainty}
\end{figure}

\subsection{Distributed Gaussian Process Model Predictive Control}

\begin{figure*}[!t]
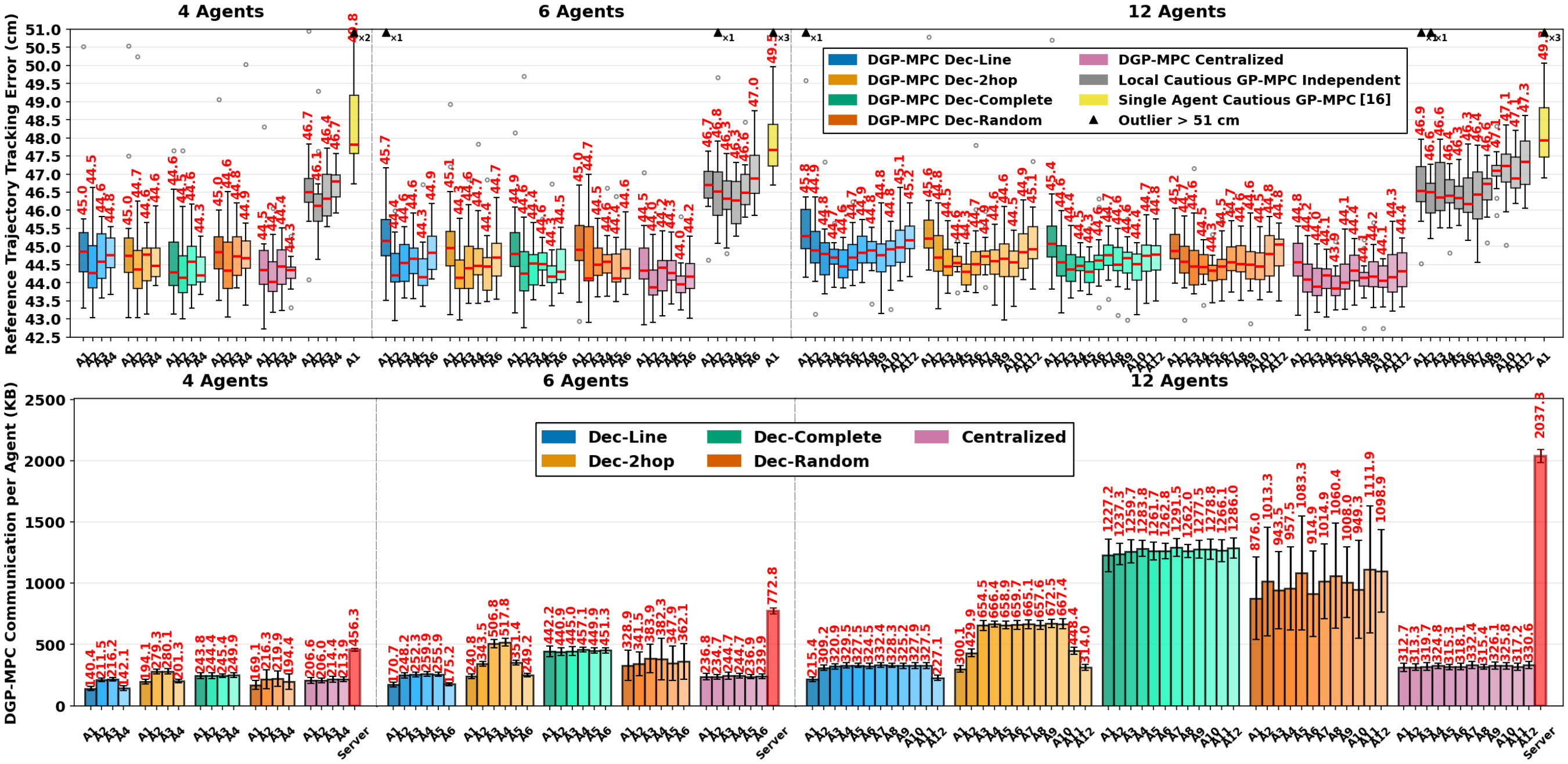

	\centering
	\includegraphics[width=\linewidth]{figures/trackingerror.pdf}\\
    \includegraphics[width=\linewidth]{figures/communication.pdf}
	\caption{\textbf{(Top)} Reference trajectory tracking error, averaged over $20$ runs. \textbf{(Bottom)} Communication per agent across topologies, averaged over $20$ runs.}
	\label{fig:trackingerrorcommunication}\vspace{-.7cm}
\end{figure*}

The DGP-MPC layer runs locally at each agent, enabling high-frequency, real-time control. 
It avoids the computational burden of real-time distributed GP training by using the aggregated mean and variance cached by DCDL, while simultaneously collecting new experiences. Before the control loop begins, a collision-free reference trajectory is generated for all agents (Alg.~\ref{alg:DGP-MPC}-[line 3]). The objective is to track the reference trajectories without any obstacle or inter-agent collisions. Thus, we exclude collision-avoidance constraints from~\eqref{eqn:chance_constraint} and assess them empirically through the resulting DGP-MPC trajectories. The uncertainty-aware behavior in DGP-MPC is ingrained by the 
covariance-tightened chance constraints~\eqref{eqn:chance_constraint}. 
Over the 
prediction horizon, the residual uncertainty is assumed to vary negligibly. To this end, for \textit{residual} mean and uncertainty propagation, we employ a local invariance approximation. DGP-MPC retrieves the globally aggregated predictive mean and variance at the current state and propagates the 
\textit{residual} mean and uncertainty. 
Note that state-dependent \textit{residual} uncertainty propagation methods
~\cite{hewing2019cautious} were explored for our multi-agent system, 
but were computationally prohibitive for real-time control. Nonetheless, we do propagate the \textit{state} uncertainty using the cached \textit{residual} mean and uncertainty (Alg.~\ref{alg:DGP-MPC}-[line~\ref{alg:propagation}]).
Each agent observes a new state $\boldsymbol{x}_m^{(t+1)}$ upon executing the generated 
control $\boldsymbol{u}_m^{(t)}$. 
The observed state is used to compute the residual dynamics, which are incorporated into the local training dataset (Alg.~\ref{alg:DGP-MPC}-[line 8--9]). To maintain shorter learning times, 
the local datasets are restricted in size through spatial stratification and experience replay buffer, ensuring retention of most critical, high-variance observations. Moreover, to reduce communication overhead and preserve data privacy, 
the local 
datasets are 
not shared. 
Similarly to~\cite{hewing2019cautious}, the proposed framework trades exact mathematical bounds for probabilistic approximations. 
The separation between learning and control introduces a time-scale decomposition, where DCDL updates the model intermittently while DGP-MPC assumes quasi-static~uncertainty. 

\section{Numerical Experiments \& Results}

\subsection{Experimental Setup}
The 
environment consists of a $2$D 
corridor 
with three obstacle types:
a \textit{pinch} narrowing the flyable width, 
a circular pillar, 
and a block obstacle 
challenge collision avoidance and tracking performance.
The task 
involves $M=\{4,6,12\}$ homogeneous quadrotors with $g_m=g$ that track collision-free reference 
trajectories generated 
to avoid obstacles and maintain an 
inter-agent distance of more than $0.5\,$\unit{m}. An initial reference trajectory disregarding obstacles is constructed for all agents and 
during execution for each agent, 
obstacle-aware reference points are computed at each time step. 

Each agent is modeled as a 6-DOF planar quadrotor with state $\boldsymbol{x} = [p_x, p_z, \phi, v_x, v_z, \dot{\phi}]^{\intercal}$ and control $\boldsymbol{u} = [F_{\text{L}}, F_{\text{R}}]^\intercal$ corresponding to individual thrusts of left and right motor with output dimension $D = 3$. The nominal model parameters are mass $m_{\text{nom}} = 0.481\,$\unit{kg}, inertia $\mathcal{J}_{\text{nom}}=0.00383 \, \textrm{kgm}^2$, and arm length $0.25\,$\unit{m}. 
The parametric mismatch is simulated by agents starting with an actual mass of $1.15m_{\text{nom}}$ 
and inertia $1.08\mathcal{J}_{\text{nom}}$. 
Time-varying dynamics arise from continuous actuator degradation and four synchronous payload drops for all agents 
at $t \in \{15,35,60,90\}\,$\unit{s}, reducing their actual mass by $5\%$, $8\%$, $12\%$, and $15\%$, respectively. 
Wear in the actuators is designed as 
$\eta(t) = \max(0.85, 1.0 - 0.0008t)$. 
All agents are 
subject to spatially varying wind fields and aerodynamic disturbances. 
The wind vector is 
$\boldsymbol{W} = [W_x, W_z]^\intercal$, where, $W_x(p_x) = 0.8 \left(1 + 0.3 \sin\left(\frac{2\pi p_x}{50}\right)\right)$ and $W_z(p_x, p_z) = 0.4 \sin\left(\frac{2\pi p_x}{30}\right) \cos\left(\frac{\pi p_z}{8}\right)$. Stochastic turbulence is modeled using an Ornstein-Uhlenbeck process with mean reversion rate $0.12$ and intensity $1.2$~\unit{m/s}. Surface-effect disturbance increases the efficiency of thrust exponentially with altitude $|p_z| < 2.0$~\unit{m}, with peak strength $45\%$.

\begin{table*}[!t]
\caption{\fontsize{7.9}{8}\selectfont DGP-MPC average execution time per agent, minimum inter-agent distance
$\xi_{\textrm{MIN}}$, original-constraint $\mathcal{V}_{\mathrm{OC}}$ and
chance-constraint $\mathcal{V}_{\mathrm{CC}}$ violation rates, and total
inter-agent collisions $\mathcal{C}$ over $20$ runs. No obstacle collisions were observed.}
\centering
\footnotesize
\setlength{\tabcolsep}{1.5pt}
\setlength{\cmidrulekern}{1pt} 
\renewcommand{\arraystretch}{1.05}

\begin{tabular}{l*{18}{c}}
\toprule
& \multicolumn{6}{c}{4 Agents} & \multicolumn{6}{c}{6 Agents} & \multicolumn{6}{c}{12 Agents} \\
\cmidrule(lr){2-7} \cmidrule(lr){8-13} \cmidrule(lr){14-19}
{Topology}
& \shortstack{MPC\\[-1pt][\unit{ms}]}
& \shortstack{DGP\\[-1pt][\unit{s}]}
& \shortstack{$\xi_{\textrm{MIN}}$\\[-1pt][\unit{cm}]}
& \shortstack{$\mathcal{V}_{\mathrm{OC}}$\\[-1pt][\%]}
& \shortstack{$\mathcal{V}_{\mathrm{CC}}$\\[-1pt][\%]}
& \shortstack{$\mathcal{C}$\\[0pt]}
& \shortstack{MPC\\[-1pt][\unit{ms}]}
& \shortstack{DGP\\[-1pt][\unit{s}]}
& \shortstack{$\xi_{\textrm{MIN}}$\\[-1pt][\unit{cm}]}
& \shortstack{$\mathcal{V}_{\mathrm{OC}}$\\[-1pt][\%]}
& \shortstack{$\mathcal{V}_{\mathrm{CC}}$\\[-1pt][\%]}
& \shortstack{$\mathcal{C}$\\[0pt]}
& \shortstack{MPC\\[-1pt][\unit{ms}]}
& \shortstack{DGP\\[-1pt][\unit{s}]}
& \shortstack{$\xi_{\textrm{MIN}}$\\[-1pt][\unit{cm}]}
& \shortstack{$\mathcal{V}_{\mathrm{OC}}$\\[-1pt][\%]}
& \shortstack{$\mathcal{V}_{\mathrm{CC}}$\\[-1pt][\%]}
& \shortstack{$\mathcal{C}$\\[0pt]} \\
\midrule

Dec-Line
& $9.2 \pm 0.3$ & $0.6 \pm 0.1$ & $113 \pm 40$ & {\color{blue}${0.3}$} & {\color{blue}${0.4}$} & {\color{blue}${0}$}
& $12.0 \pm 0.4$ & $1.3 \pm 0.2$ & $90 \pm 24$ & {\color{blue}${0.3}$} & {\color{blue}${0.4}$} & {\color{blue}${0}$}
& $17.1 \pm 0.3$ & $2.1 \pm 0.2$ & $98 \pm 26$ & {\color{blue}${0.3}$} & {\color{blue}${0.4}$} & $1$ \\

Dec-2hop
& {\color{blue}${8.8 \pm 0.3}$} & $0.5 \pm 0.1$ & $107 \pm 34$ & {\color{blue}${0.3}$} & {\color{blue}${0.4}$} & {\color{blue}${0}$}
& $11.6 \pm 0.3$ & $1.1 \pm 0.1$ & $88 \pm 24$ & {\color{blue}${0.3}$} & {\color{blue}${0.4}$} & {\color{blue}${0}$}
& $17.5 \pm 0.5$ & $2.3 \pm 0.3$ & $97 \pm 25$ & {\color{blue}${0.3}$} & $0.5$ & $3$ \\

Dec-Com.
& $9.1 \pm 0.2$ & {\color{blue}${0.4 \pm 0.05}$} & $109 \pm 38$ & {\color{blue}${0.3}$} & {\color{blue}${0.4}$} & {\color{blue}${0}$}
& $11.8 \pm 0.3$ & {\color{blue}${0.7 \pm 0.1}$} & {\color{blue}${93 \pm 23}$} & {\color{blue}${0.3}$} & {\color{blue}${0.4}$} & {\color{blue}${0}$}
& {\color{blue}${16.9 \pm 0.2}$} & {\color{blue}${1.8 \pm 0.2}$} & {\color{blue}${101 \pm 22}$} & $0.4$ & $0.5$ & {\color{blue}${0}$} \\

Dec-Ran.
& $9.3 \pm 0.2$ & $0.7 \pm 0.2$ & {\color{blue}${116 \pm 39}$} & {\color{blue}${0.3}$} & {\color{blue}${0.4}$} & {\color{blue}${0}$}
& {\color{blue}${11.5 \pm 0.3}$} & $1.1 \pm 0.2$ & $91 \pm 24$ & {\color{blue}${0.3}$} & {\color{blue}${0.4}$} & {\color{blue}${0}$}
& $17.3 \pm 0.3$ & $2.2 \pm 0.2$ & $100 \pm 25$ & {\color{blue}${0.3}$} & $0.5$ & {\color{blue}${0}$} \\

Central.
& $9.1 \pm 0.2$ & $0.6 \pm 0.1$ & $112 \pm 35$ & {\color{blue}${0.3}$} & {\color{blue}${0.4}$} & {\color{blue}${0}$}
& $12.3 \pm 0.3$ & $1.0 \pm 0.1$ & $93 \pm 24$ & {\color{blue}${0.3}$} & {\color{blue}${0.4}$} & $1$
& $19.9 \pm 0.4$ & $2.1 \pm 0.2$ & $101 \pm 24$ & $0.4$ & $0.5$ & {\color{blue}${0}$} \\

\midrule

Independ.
& $8.7 \pm 0.2$ & $0.2 \pm 0.01$ & $104 \pm 35$ & $0.7$ & $0.9$ & $0$
& $10.8 \pm 0.2$ & $0.3 \pm 0.01$ & $77 \pm 21$ & $0.7$ & $0.9$ & $4$
& $14.8 \pm 0.3$ & $0.6 \pm 0.02$ & $90 \pm 28$ & $0.7$ & $0.9$ & $10$ \\

\bottomrule
\end{tabular}\vspace{-0.4cm}
\label{tab:times}
\end{table*}

Cautious MPC~\eqref{eqn:cautiousmpcopt} for all agents is executed using the ACADOS solver with a prediction horizon $H=10$ steps and a sampling rate $ 0.05$~\unit{s}. The 
penalized matrices are set $Q = \text{diag}(400, 400, 10, 60, 60, 3)$ and $R = \text{diag}(0.01, 0.01)$. 
Individual chance constraints~\eqref{eqn:chance_constraint} are 
enforced on all state variables with per-constraint violation probability $\delta_c =0.05$. 
A sliding window of the latest $100$ observations is used for training. 
We use stratified spatial sampling and an experience replay buffer of size $30$ for 
regions 
near obstacles. 
For each independently learned acceleration-residual output $[\Delta\dot{v_x}, \Delta\dot{v_z}, \Delta\ddot{\phi}]$, agents exchange GP 
hyperparameters (lengthscales for $[v_x, v_z, \dot{\phi}, F_{\text{L}}, F_{\text{R}}]$, 
signal variance, and noise variance) during training. During coordination, they share the resulting predictive means and variances. Raw training data is never communicated.
For distributed GP 
training (apx-GP, DEC-apx-GP) we use penalty parameter $\rho = 50$, constant Lipschitz parameter $L_m=50$, and $s^{\text{max}}=5$ for all agents. The convergence threshold  $\varepsilon$ for residuals in apx-GP, DEC-apx-GP, and 
DEC-rBCM is set to~$10^{-3}$.

The proposed centralized and decentralized GP-MPC frameworks are evaluated against three baseline strategies. 
\textit{Independent Multi-agent Cautious GP-MPC}, 
where agents operate in complete isolation, i.e., they train their local GP models without sharing any hyperparameters or predictions. 
\textit{Multi-agent Cautious MPC with no learning}, where 
the controller 
has fixed uncertainty estimate  ($\sigma = 6$ m/s$^2$) 
for all agents, 
instead of a learned GP model. 
\textit{Single-agent Cautious GP-MPC}, where a single quadrotor performs cautious MPC~\cite{hewing2019cautious}, providing a single-agent reference.
We 
employ four 
decentralized topologies $\mathcal{G}$: line, 2-hop, complete, and 
connected Erd\H{o}s--R\'enyi graph with 50\% edge probability. 

\subsection{Results \& Discussion}
Agents that implement Multi-agent Cautious MPC with no learning fail to adapt to the spatially varying wind fields and the changes in dynamics induced by payload drops (Fig.~\ref{fig:scenario}). 
The uncertainty averaged across $12$ agents varies as, Dec-Line: $0.79\pm0.76$, Dec-2hop: $0.67\pm0.82$, Dec-Complete: $0.51\pm0.92$, Dec-Random: $0.69\pm0.83$, Centralized: $0.48\pm0.92$ and Independent: $1.43\pm0.61$. The high uncertainty in the Independent baseline 
leads to conservative control, almost doubling the time needed to reach the goal compared to DGP-MPC, which is apparent from the payload drop positions. 
In Fig.~\ref{fig:gpuncertainty}, DGP-MPC demonstrates accelerated residual 
learning with 
reduced uncertainty in both centralized and decentralized topologies. 
The observed uncertainty reduction empirically validates Prop.~\ref{prop:uncertainty_reduction} and substantiates the learning advantages gained from coordination in DCDL compared to local GP training 
without communication. In addition, 
DGP-MPC performs multi-agent control precisely (Fig.~\ref{fig:trackingerrorcommunication}-top), where the reference trajectory tracking error for centralized and decentralized DGP-MPC is lower than 
the Independent 
and the Single-agent 
baselines.
A comparison between centralized and decentralized DGP-MPC 
(Fig.~\ref{fig:trackingerrorcommunication}-bottom) reports 
higher communication overhead per agent 
in decentralized 
than in centralized DGP-MPC. 
Table~\ref{tab:times} shows that DGP-MPC maintains a higher minimum inter-agent distance $\xi_{\textrm{min}}$ compared to the independent baseline. 
DGP-MPC achieves comparable execution time across topologies and fleet sizes, all within $50\,$\unit{ms} control period.
DGP-MPC reduced the inter-agent collisions from $14$ to $5$ and roughly halved both the original and tightened chance-constraint violation rates relative to the independent baseline. Finally, with $12$ agents and line topology, we conduct a learning-staleness study by varying the DCDL retraining/cache update interval from 0 to $10\,$\unit{s} while keeping the control rate unchanged. DGP-MPC performance 
remains comparable for learning delays up to $5\,$\unit{s}, whereas longer delays lead to substantially higher tracking errors and collisions as the agents cannot adapt sufficiently before entering 
the pinch obstacle.

\section{Conclusion and Future Work}
This paper introduces a distributed GP-based model predictive control (DGP-MPC) method that enables real-time and uncertainty-aware control of multi-agent systems by collaboratively learning the residual dynamics. To handle the computationally expensive distributed GP learning, distributed consensus dynamics learning (DCDL) \textit{asynchronously }updates the global posterior of the unknown 
dynamics. 
Extensive numerical experiments with multi-agent quadrotors 
navigating a constrained environment demonstrate accelerated learning convergence and improved tracking capabilities compared to approaches with no coordination or learning. 
Formal recursive feasibility and closed-loop stability guarantees for DGP-MPC are left for future work.

\normalem
\bibliographystyle{IEEEtran}
\bibliography{references}

\end{document}